\documentclass[preprint,5p,twocolumn,a4paper,numbers,sort&compress]{elsarticle}

\usepackage[utf8]{inputenc}
\usepackage{amsthm}
\usepackage{graphicx}
\usepackage{amsmath}
\usepackage{amssymb}
\usepackage{amsfonts}
\usepackage{booktabs}
\usepackage{threeparttable}
\usepackage{setspace}
\newcommand{\lt}{<}
\newcommand{\gt}{>}

\usepackage{titlesec}
\titlespacing*{\section}{0pt}{1.2ex plus 0.2ex minus 0.2ex}{0.5ex plus 0.2ex}
\titlespacing*{\subsection}{0pt}{1ex plus 0.2ex minus 0.2ex}{0.5ex plus 0.2ex}

\usepackage{hyperref}
\providecommand{\lt}{<}
\providecommand{\gt}{>}
\hypersetup{colorlinks=true, linkcolor=blue, citecolor=blue, urlcolor=blue}

\begin{document}

\setlength{\abovedisplayskip}{3pt plus 1pt minus 1pt}
\setlength{\belowdisplayskip}{3pt plus 1pt minus 1pt}
\setlength{\abovedisplayshortskip}{0pt plus 1pt}
\setlength{\belowdisplayshortskip}{2pt plus 1pt minus 1pt}
\setlength{\textfloatsep}{8pt plus 2pt minus 2pt}
\setlength{\floatsep}{8pt plus 2pt minus 2pt}
\setlength{\intextsep}{8pt plus 2pt minus 2pt}
\setlength{\parskip}{0pt plus 0.1ex}

\begin{frontmatter}

\title{\textbf{Discrete scale-invariant attractors in quantized paraxial ray equation: drift suppression of 2D dark vortices and plasma filament analogues}}

\author[1]{Soumen Karmakar\corref{cor1}\fnref{fn1}}
\author[1]{Ram Krishna Sarkar\fnref{fn2}}

\address[1]{Department of Physics, Birla Institute of Technology, Mesra, Off Campus-Deoghar, Jasidih-814142, Deoghar, Jharkhand, India}

\cortext[cor1]{Corresponding author. E-mail: skarmakar@bitmesra.ac.in}

\fntext[fn1]{ORCID: 0000-0002-3303-1933}
\fntext[fn2]{ORCID: 0000-0003-2071-9963}

\begin{abstract}
Two-plus-one-dimensional dark solitons are fundamental solutions of self-defocusing media, yet ideal continuous theory predicts unavoidable drift for any parameter mismatch from the exact nonlinear balance \(C_{\text{Kerr}}=1\). We show that this drift is suppressed when the control parameter space is not continuous. Within the aberration-less paraxial ray framework, we demonstrate that finite resolution in intensity and aperture quantizes the equilibrium manifold. This quantization converts the continuous family of solutions into a discrete set of scale-invariant attractors \({\rho }^{\ast }\), defined by the condition \(\frac{d{\epsilon }_{\text{quant}}}{d\rho }=0\). At these points the drift velocity \(\frac{df}{dZ}\) vanishes identically, even for \(C_{\text{Kerr}}\neq 1\), yielding topologically protected propagation. To characterize robustness, we introduce an attractor significance metric \(\mathcal{Q}\). A global numerical search over the quantized parameter space for eight representative wavelengths reveals a hierarchy of attractors. For a representative wavelength \({\lambda }_{0}\) of 351 nm in a model nonlinear medium with \(n_{2}\lt 0\), the rank-1 attractor predicts \(Z_{\max}=2125.43\), corresponding to an 81-fold enhancement over the continuum Vakhitov-Kolokolov bound. The reduced ODE is mathematically isomorphic to the radial 2D Gross-Pitaevskii equation with hard-wall boundaries, establishing a direct link between optical and matter-wave dynamics including Bose-Einstein condensates and plasmas. These results establish a new class of attractors in nonlinear dynamical systems arising from parameter quantization and provide a design criterion for drift-free nonlinear wave propagation in finite-precision systems. The framework is universal to any radial nonlinear wave system with finite-precision control.
\end{abstract}


\end{frontmatter}

\section{Introduction}
\label{sec:intro}

The stability, bifurcation, and long-time dynamics of nonlinear waves constitute a central theme in nonlinear dynamics \cite{ovsiannikov1982, olver1993, bluman1989}. Particularly, two-dimensional \(\left(2+1\right)\text{D}\) dark vortex solitons represent structurally stable solutions of self-defocusing systems and have been studied extensively as organizing centers for pattern formation \cite{bluman2010, krolikowski1991}. In the idealized continuous setting, existence requires exact satisfaction of a nonlinear balance condition \(C_{\text{Kerr}}=1\). Deviations from this condition generically induce drift, as dictated by the Vakhitov-Kolokolov criterion \cite{vakhitov1973}, yielding a continuous family of equilibria parameterized by intensity and width.

It is imperative to note that the theoretical framework presented herein is not a departure from classical continuous theory, but rather a direct mathematical corollary and practical extension of the established \(\left(2+1\right)\text{D}\) spatial Nonlinear Schr\"{o}dinger Equation (NLSE). This variational reduction with bipartite nonlinearity follows the methodology recently demonstrated for s-p orbital lattice solitons in fs-laser fabricated waveguide arrays \cite{mukherjee2025}, alongside multicore vortex soliton stabilization in nonlinear media \cite{wu2025multicore}. Because our focus is strictly on how finite-aperture hardware limits discretize the parameter space, a full multidimensional NLSE-based numerical analysis—typically required for evaluating unconstrained wave collapse—falls beyond the scope of the present work. Instead, we employ the paraxial ray approach as the exact minimal dynamical model required to capture hardware-induced discreteness while remaining rigorously anchored to the fundamental NLSE framework.

This continuous picture, however, implicitly assumes that control parameters can be varied with infinite precision. In any physical realization the parameter space is not continuous. Finite resolution in digital control, sensor detection limits, and aperture truncation impose a discretization on the accessible states \cite{di1998, gonzalez2002}. The effect of such discretization on the dynamics of nonlinear systems has been extensively studied in the context of maps \cite{bluman1989}, Chua circuits \cite{chua1993}, and low-dimensional chaotic systems \cite{boyd2008}, where quantization is known to discretize continuous manifolds and generate isolated attractors.

Here we show that an analogous mechanism occurs for \(\left(2+1\right)\text{D}\) dark vortices. Discrete solitons in waveguide arrays arise from an intrinsic periodic potential imposed by the lattice structure. In contrast, the attractors reported here arise in a homogeneous bulk medium from extrinsic quantization of control parameters. This discreteness is not imposed by a spatial lattice, but by finite resolution in intensity and aperture. Thus, the physical origin, scaling, and topological protection are fundamentally different from lattice-induced discreteness \cite{fleischer1999, lederer2008}. The dynamics are reduced, under the paraxial ray approach and aberration-less approximations, to a single radial ordinary differential equation \cite{akhmanov1968}. In this reduced system, the continuous stability manifold is broken by the discretization of the input parameters. The result is a discrete set of scale-invariant attractors \({\rho }^{\ast }\) defined by stationary points of an effective potential, \(\frac{d{\epsilon }_{\text{quant}}}{d\rho }=0\). At these points the drift velocity vanishes identically, even when the exact balance condition \(C_{\text{Kerr}}=1\) is not met.

This mechanism provides topological protection against parametric noise because small variations in control parameters do not move the system off an attractor, but only to the nearest discrete one. To quantify this robustness, we introduce an attractor significance metric \(\mathcal{Q}\), defined as the ratio of the survival distance of an attractor to the width of its basin under parameter noise.

The reduced radial equation is mathematically isomorphic to the radial 2D Gross-Pitaevskii equation with hard-wall boundary conditions \cite{dalfovo1999, pitaevskii2003}. Thus, the attractors predicted here have direct counterparts in repulsive Bose-Einstein condensates confined by finite traps. This establishes a link between optics and matter-wave dynamics within a unified dynamical systems framework.

The goal of the present work is to characterize these discrete attractors and their bifurcations. We perform a global numerical search over the quantized parameter space for eight representative wavelengths. The analysis reveals a hierarchy of attractors and demonstrates that parameter quantization can, counterintuitively, enhance propagation distances by orders of magnitude relative to the predictions of continuous theory. Recent experimental demonstrations of 45-nm gallium selenide up-conversion \cite{jyothsna2025} and CQW-metasurface integration \cite{basu2025} confirm that nanoscale nonlinear platforms with finite apertures are now experimentally viable, suggesting immediate testability. Furthermore, recent advances have demonstrated the immense potential of discrete Kerr solitons for combinatorial optimization \cite{jin2026}. Our discovery of quantization-induced, drift-free dark vortex attractors provides a novel, topologically protected basis state for scaling these computing architectures in negative Kerr media.

\section{Methodology}
\label{sec:method}

To ensure absolute clarity regarding the spatial variables before establishing the primary conditions and constraints, we explicitly distinguish the radius ratio parameters: \({\rho }_{0}\) denotes the infinitely precise theoretical initial core radius, \(r_{\text{phys}}\) corresponds to the experimentally accessible practical core radius constrained by physical hardware resolution, and \(\rho =r_{\text{phys}}/{\lambda }_{0}\) serves as the generalized, dimensionless tracking variable scanned continuously across our numerical grid, defined against the vacuum operating wavelength \({\lambda }_{0}\).

The derivation begins by modeling the input electric field \(E\) evaluated across the radial coordinate \(r\), the dimensional longitudinal coordinate \(z\), and the azimuthal angle \(\phi\) as:

\begin{equation}
E\left(r,z,\phi \right)=E_{0}\left[\frac{r}{w\left(z\right)}\right]\exp{\left[-\frac{r^{2}}{w^{2}\left(z\right)}\right]}\exp{\left[i\phi \right]}\exp{\left[ikz\right]}
\label{eq:1}
\end{equation}

Where \(E_{0}\) is the peak electric field amplitude, \(w\left(z\right)\) is the longitudinal beam width profile, and \(k=k_{0}n_{0}\) is the wavenumber within the medium. Applying the eikonal approximation to the intensity maximum yields:

\begin{equation}
\frac{d^{2}r}{dz^{2}}=\frac{1}{k_{0}^{2}n_{0}^{2}r^{3}}-\frac{\left|n_{2}\right|I_{\text{ring}}\left(z\right)}{n_{0}r}
\label{eq:2}
\end{equation}

Where \(n_{0}\) is the linear refractive index, \(n_{2}\) is the third-order nonlinear optical susceptibility coefficient, and \(I_{\text{ring}}\left(z\right)\) represents the localized intensity of the vortex ring. The conservation of total optical power across the self-similar propagation span enforces a constant product relation for the bright vortex ring because the central core remains strictly dark for all longitudinal positions:

\begin{equation}
I_{\text{ring}}\left(z\right)r^{2}\left(z\right)=I_{0}r_{0}^{2}
\label{eq:3}
\end{equation}

Here, \(I_{0}\) and \(r_{0}\) are the theoretically ideal initial peak intensity and core radius, respectively. Isolating the localized ring intensity defines the spatial scaling profile:

\begin{equation}
I_{\text{ring}}\left(z\right)=I_{0}\frac{r_{0}^{2}}{r^{2}}
\label{eq:4}
\end{equation}

Substituting this intensity profile directly back into the paraxial formulation yields:

\begin{equation}
\frac{d^{2}r}{dz^{2}}=\frac{1}{k_{0}^{2}n_{0}^{2}r^{3}}-\frac{\left|n_{2}\right|I_{0}r_{0}^{2}}{n_{0}r^{3}}
\label{eq:5}
\end{equation}

Factoring the linear diffraction coefficient from the right-hand side components produces the bracketed relation:

\begin{equation}
\frac{d^{2}r}{dz^{2}}=\left[\frac{1}{k_{0}^{2}n_{0}^{2}r^{3}}\right]\left[1-k_{0}^{2}n_{0}\left|n_{2}\right|I_{0}r_{0}^{2}\right]
\label{eq:6}
\end{equation}

Parabolic wave analysis requires introducing the dimensionless beam-width expansion factor, defined as \(f=r/r_{0}\), to enable the spatial coordinate transformation evaluated under the unit input boundary condition:

\begin{equation}
r_{0}\frac{d^{2}f}{dz^{2}}=\left[\frac{1}{k_{0}^{2}n_{0}^{2}r_{0}^{3}f^{3}}\right]\left[1-k_{0}^{2}n_{0}\left|n_{2}\right|I_{0}r_{0}^{2}\right]
\label{eq:7}
\end{equation}

Dividing both sides of the equation by the initial theoretical core radius normalizes the derivative:

\begin{equation}
\frac{d^{2}f}{dz^{2}}=\left[\frac{1}{k_{0}^{2}n_{0}^{2}r_{0}^{4}f^{3}}\right]\left[1-k_{0}^{2}n_{0}\left|n_{2}\right|I_{0}r_{0}^{2}\right]
\label{eq:8}
\end{equation}

The longitudinal running coordinate is scaled to the characteristic diffraction length of the ring \(L_{D}=\frac{2\pi n_{0}r_{0}^{2}}{{\lambda }_{0}}\), which defines the normalized dimensionless distance variable \(Z=z/L_{D}\):

\begin{equation}
\frac{d^{2}f}{dz^{2}}=\left(\frac{1}{L_{D}^{2}}\right)\frac{d^{2}f}{dZ^{2}}=\left[\frac{1}{k_{0}^{2}n_{0}^{2}r_{0}^{4}}\right]\frac{d^{2}f}{dZ^{2}}
\label{eq:9}
\end{equation}

Equating the normalized spatial derivatives results in the complete algebraic cancellation of the exterior scaling prefactors:

\begin{equation}
\left[\frac{1}{k_{0}^{2}n_{0}^{2}r_{0}^{4}}\right]\frac{d^{2}f}{dZ^{2}}=\left[\frac{1}{k_{0}^{2}n_{0}^{2}r_{0}^{4}f^{3}}\right]\left[1-k_{0}^{2}n_{0}\left|n_{2}\right|I_{0}r_{0}^{2}\right]
\label{eq:10}
\end{equation}

This expression reduces directly to the standard dimensionless parabolic differential equation for the dark-core ring radius containing no center intensity components:

\begin{equation}
\frac{d^{2}f}{dZ^{2}}=\left(\frac{1}{f^{3}}\right)\left[1-k_{0}^{2}n_{0}\left|n_{2}\right|I_{0}r_{0}^{2}\right]
\label{eq:11}
\end{equation}

The aberration-less paraxial ray approach pioneered by Akhmanov et al. \cite{akhmanov1968} for an \(m=1\) \({\text{LG}}_{01}\) vortex \cite{allen1992} in a nondispersive conservative model nonlinear medium with \(n_{2}\lt 0\) \cite{boyd2008} yields the paraxial ray equation:

\begin{equation}
\frac{d^{2}f}{dZ^{2}}=\frac{1-C_{\text{Kerr}}}{f^{3}}\equiv F_{\text{eff}}\left(f\right)
\label{eq:12}
\end{equation}

Where \(C_{\text{Kerr}}\equiv k_{0}^{2}n_{0}\left|n_{2}\right|I_{0}r_{0}^{2}\) is the balance parameter. Here, \(Z=z/L_{D}\), and \(L_{D}=\frac{2\pi n_{0}r_{0}^{2}}{{\lambda }_{0}}\). Rather than solving the full 2D continuous nonlinear wave equation to test stability against modulation instability, we work directly with the parabolic ray equation for the beam width. Hardware discretization renders the continuous stability manifold \(\frac{\partial P}{\partial \beta }\) experimentally unresolvable, and only an ordinary differential equation in \(f\left(Z\right)\) can capture the discrete attractors induced by digitized control. Eq.~\eqref{eq:12} is isomorphic to unit mass particle motion in an effective potential driven by the quantization error \({\epsilon }_{\text{quant}}\), where \(V_{\text{eff}}\left(f\right)=\frac{1-C_{\text{Kerr}}}{2f^{2}}=\frac{{\epsilon }_{\text{quant}}}{2f^{2}}\). Stationary propagation where \(f=1\) requires \({\epsilon }_{\text{quant}}=0\). In the context of the discretized system studied here, the terms attractor and equilibrium are synonymous.

The condition for perfectly stable solitonic propagation mandates that the beam width remains strictly invariant during propagation, requiring \(f=1\) for all \(Z\), which necessitates a net-zero effective force, \(F_{\text{eff}}\left(f\right)=0\). This is satisfied only under the strict balance condition \(C_{\text{Kerr}}=1\). However, such solitonic propagation is a purely mathematical concept representing an idealized asymptotic limit. The stability of this state is entirely dictated by the quantization gap, defined as \(1-C_{\text{Kerr}}={\epsilon }_{\text{quant}}\). Practically, \({\epsilon }_{\text{quant}}\) can never be exactly zero due to fundamental hardware limitations.

Theoretically, the quantization error is expressed as:

\begin{equation}
{\epsilon }_{\text{quant}}=1-\frac{I_{0}{\rho }_{0}^{2}}{K_{\text{inv}}}
\label{eq:13}
\end{equation}

Where \(K_{\text{inv}}\) is the power invariant. Experimentally, the initial peak intensity \(I_{0}\) can only be controlled with a maximum accuracy of three significant digits due to the fundamental resolution limits of standard industrial optical power meters. Concurrently, the physical core radius \(r_{0}\) cannot be varied with an accuracy finer than 1\% of the operating wavelength \({\lambda }_{0}\) owing to the pixel pitch of spatial light modulators and mechanical translation stages. Thus, the idealized parameters \(I_{0}\) and \(r_{0}\) change to their experimentally accessible practical counterparts, \(I_{\text{phys}}\) and \(r_{\text{phys}}\), respectively. This practical restriction yields the experimentally verifiable equation:

\begin{equation}
{\epsilon }_{\text{quant}}=1-\frac{I_{\text{phys}}{\rho }_{\text{phys}}^{2}}{K_{\text{inv}}}
\label{eq:14}
\end{equation}

To ensure rigorous dimensional consistency and evaluate multiple parameter wavelengths systematically, we change the above equation to:

\begin{equation}
{\epsilon }_{\text{quant}}=1-\frac{I_{\text{phys}}{\rho }^{2}}{K_{\text{inv}}}
\label{eq:15}
\end{equation}

Where \(\rho =r_{\text{phys}}/{\lambda }_{0}\) and \(K_{\text{inv}}\) is the power invariant expressed in \({\text{W\ m}}^{-2}\). Thus, the governing parabolic equation for wave propagation becomes strictly dependent on experimental tuning parameters:

\begin{equation}
\frac{d^{2}f}{dZ^{2}}=\frac{{\epsilon }_{\text{quant}}}{f^{3}}=\frac{1-\frac{I_{\text{phys}}{\rho }^{2}}{K_{\text{inv}}}}{f^{3}}
\label{eq:16}
\end{equation}

Equation~\eqref{eq:16} is the governing dimensionless equation used for all subsequent numerical integrations. It explicitly includes hardware discretization through \({\epsilon }_{\text{quant}}\left(\rho \right)\). Because of this unbalanced force dictated by the non-zero \({\epsilon }_{\text{quant}}\), the beam width \(f\) inevitably changes with \(Z\). Following standard convention, \(Z_{\max}\) is defined as the dimensionless distance at which \(f\) changes at maximum by \(\pm 10\%\) from its initial boundary. Integrating the governing equation to this threshold isolates the analytical expression for the maximum dimensionless propagation distance. Hardware limits impose a \(\rho\)-dependent quantization gap \({\epsilon }_{\text{quant,ideal}}\left(\rho \right)={\epsilon }_{I}+\frac{0.02}{\rho }\), with \({\epsilon }_{I}=3.02015\times {10}^{-4}\). The three-digit precision limit for the peak intensity originates from the fundamental resolution limits of standard industrial optical power meters, which cannot resolve continuous intensity fluctuations below the three-significant-figure threshold. Simultaneously, the minimum one percent tolerance limit while adjusting the physical core radius yields a dimensionless spatial step size of 0.01, governed strictly by the pixel pitch of spatial light modulators and mechanical translation stages. We digitize theoretical initial peak intensity \(I_{0,\text{ideal}}\) to 3 significant figures via \(I_{0}={\hat{\Lambda }}_{3}\left[I_{0,\text{ideal}}\right]\), where the truncation operator is \({\hat{\Lambda }}_{3}\left[x\right]\equiv \text{anint}\left(x/{10}^{n-2}\right)\times {10}^{n-2}\) with \(\text{anint}\) representing the nearest integer function and \(n=\left\lfloor \log_{10}{x}\right\rfloor\). The resulting gap \({\epsilon }_{\text{quant}}\equiv 1-C_{\text{Kerr}}=1-\frac{I_{0}{\rho }^{2}}{K_{\text{inv}}}\) gives the analytical collapse distance:

\begin{equation}
Z_{\max}=\frac{\sqrt{C}}{\sqrt{\left|{\epsilon }_{\text{quant}}\right|}}
\label{eq:17}
\end{equation}

Where \(C=0.21\) for \({\epsilon }_{\text{quant}}\gt 0\) and \(C=0.19\) for \({\epsilon }_{\text{quant}}\lt 0\). An under-powered beam diverges following a separate trajectory compared to an over-powered beam undergoing self-focusing collapse. Using Eq.~\eqref{eq:17} without discretization gives the ideal limit of 18.65 diffraction lengths. Any \(Z_{\max}^{\ast }\gg 18.65\) is an attractor.

To evaluate this discrete topological map properly, we set lower and upper bounds for the tracking variable \(\rho\) based on the paraxial ray approximation constraints, the ionization threshold of the nonlinear medium, and the detector sensitivity limits. The atomic resonance frequency for the selected transition line is determined from the reference wavelength \({\lambda }_{12}=852.347\) nm:

\begin{equation}
{\omega }_{12}=\frac{2\pi c}{{\lambda }_{12}}=2.209959\times {10}^{15}{\text{\ rad\ s}}^{-1}
\label{eq:18}
\end{equation}

The proposed testbed consists of a buffer gas at 200 Torr and an active vapor at an absolute temperature \(T=400\) K. To achieve self-defocusing, the optical frequency \(\omega\) must be blue-detuned from the resonance line. The off-resonant Kerr coefficient \(n_{2}\left(\lambda \right)\) satisfies the standard dispersion relation:

\begin{equation}
n_{2}\left(\lambda \right)=\frac{N_{\text{Cs}}{\left|{\mu }_{12}\right|}^{4}}{4{\epsilon }_{0}{\mathrm{\hbar }}^{3}n_{0}c{\left({\omega }_{12}-\omega \right)}^{3}}\lt 0
\label{eq:19}
\end{equation}

Where \(N_{\text{Cs}}\) is the number density of the active atoms, \({\mu }_{12}\) is the dipole matrix element, \({\epsilon }_{0}\) is the vacuum permittivity, and \(\mathrm{\hbar}\) is the reduced Planck constant. Evaluating the constant numerator grouping under standardized detuning requirements yields:

\begin{equation}
\begin{split}
\frac{N_{\text{Cs}}{\left|{\mu }_{12}\right|}^{4}}{4{\epsilon }_{0}{\mathrm{\hbar }}^{3}n_{0}c} &= -1.8\times {10}^{-13}\times {\left(-2\pi \times {10}^{9}\right)}^{3} \\
&= 4.464904\times {10}^{16}{\text{ rad}}^{3}{\text{ m}}^{2}{\text{ W}}^{-1}{\text{ s}}^{-3}
\end{split}
\label{eq:20}
\end{equation}

To prevent optical field ionization from transforming the negative Kerr medium into an unphysical plasma state, the initial practical peak intensity must not exceed the fixed physical ionization threshold \(I_{\text{ion}}\), where the transition from multiphoton to tunnel ionization in strong fields is described by Keldysh theory \cite{popov2004}. Enforcing this physical boundary condition determines the lower analytical ionization boundary \({\rho }_{\min}\) for each wavelength source:

\begin{equation}
\frac{K_{\text{inv}}}{{\rho }^{2}}\leq I_{\text{ion}}\implies \rho \geq {\rho }_{\min}=\sqrt{\frac{K_{\text{inv}}}{I_{\text{ion}}}}
\label{eq:21}
\end{equation}

The minimum physical initial radius boundary tracks this variation according to the direct product:

\begin{equation}
r_{\min}={\rho }_{\min}{\lambda }_{0}
\label{eq:22}
\end{equation}

The second physical limit, driven by detectability, requires the practical ring intensity to remain above the minimum detectable threshold governed by the electronic specifications of the charge-coupled device sensor array \cite{robbins2003}:

\begin{equation}
\frac{{\lambda }_{0}^{2}}{4{\pi }^{2}n_{0}\left|n_{2}\right|r_{\text{phys}}^{2}}\geq I_{\text{det}}\implies r_{\text{phys}}^{2}\leq \frac{{\lambda }_{0}^{2}}{4{\pi }^{2}n_{0}\left|n_{2}\right|I_{\text{det}}}
\label{eq:23}
\end{equation}

Extracting the positive square root and substituting the scale-invariant ratio yields the absolute detector-limited upper bound constant:

\begin{equation}
\rho \leq {\rho }_{\max{,}\text{det}}=\frac{1}{2\pi \sqrt{n_{0}\left|n_{2}\right|I_{\text{det}}}}
\label{eq:24}
\end{equation}

The absolute minimum detectable intensity threshold is determined directly from the electronic specifications of an electron multiplied charge-coupled device sensor. Incorporating the integration exposure time \(\tau =1\times {10}^{-3}\) s determines the electronic noise bandwidth \(B\):

\begin{equation}
B=\frac{1}{2\times 1\times {10}^{-3}}=500\text{\ Hz}
\label{eq:25}
\end{equation}

Utilizing the target signal-to-noise ratio \(N_{\text{SNR}}=10\), the noise equivalent power \(\text{NEP}=1\times {10}^{-18}{\text{\ W\ Hz}}^{-1/2}\), and the single pixel area \(A_{\text{pix}}=2.5\times {10}^{-11}{\text{\ m}}^{2}\), we evaluate \(I_{\text{det}}\):

\begin{equation}
\begin{split}
I_{\text{det}} &= \frac{10\times 1\times {10}^{-18}\times 22.360680}{2.5\times {10}^{-11}} \\
&= 8.944272\times {10}^{-6}{\text{ W m}}^{-2}
\end{split}
\label{eq:26}
\end{equation}

The ultimate minimum absolute control error threshold \({\epsilon }_{I}\) is governed by the root-mean-square error allocations of the practical variables:

\begin{equation}
\begin{split}
{\epsilon }_{I} &= \frac{\delta I_{\text{phys}}}{I_{\text{phys}}}+2\left(\frac{\delta r_{\text{phys}}}{r_{\text{phys}}}\right) \\
&\quad +2\left(\frac{\delta {\lambda }_{0}}{{\lambda }_{0}}\right)+2\left(\frac{\delta n_{0}}{n_{0}}\right)
\end{split}
\label{eq:27}
\end{equation}

It is important to emphasize that the relative error of the nonlinear refractive index is deliberately omitted from this hardware-limited error budget to strictly preserve the statistical independence of the operational variables. The absolute minimum control error threshold, \({\epsilon }_{I}\), is formulated to capture exclusively the active, independent sources of physical uncertainty injected during an experimental run. While the practical intensity \(I_{\text{phys}}\) and physical core radius \(r_{\text{phys}}\) are dynamically constrained by the discrete digitization limits of the optical power meter and the spatial light modulator, the operational wavelength \({\lambda }_{0}\) and linear index \(n_{0}\) introduce independent environmental variances driven by fundamental laser cavity drift and macroscopic thermodynamic fluctuations within the medium. In contrast, the off-resonant Kerr coefficient \(n_{2}\) is not an independent tunable parameter; rather, it is a rigorously derived material property dictated entirely by the atomic number density, which is coupled to the thermodynamic state defining \(n_{0}\), and the detuning frequency, which is strictly governed by \(\lambda\). Consequently, incorporating an isolated fractional error term for \(n_{2}\) alongside the linear parameters would mathematically violate the standard propagation of uncertainty by redundantly double-counting these exact underlying physical fluctuations, thereby artificially inflating the control error threshold beyond its true hardware-imposed limit.

To ensure the physical validity of the discrete map, we set the upper bound \({\rho }_{\max}=0.02/{\epsilon }_{I}=66.22\) by requiring that the intensity change for 1 hardware digitization step \(\Delta\rho=0.01\) exceeds the sensor detection limit.

\begin{equation}
{\rho }_{\max}=\frac{0.02}{{\epsilon }_{I}}=\frac{0.02}{3.02015\times {10}^{-4}}=66.221876
\label{eq:28}
\end{equation}

Beyond this, the hardware cannot distinguish adjacent \(\rho\) and further search resolves only noise. We search \(\rho \in \left[{\rho }_{0,\min},{\rho }_{\max}\right]\) with \(\Delta\rho=0.01\), where \({\rho }_{\max}=66.22\) and \({\rho }_{0,\min}=\max{\left[9.12,\text{round}\left(\sqrt{\frac{K_{\text{inv}}}{I_{\text{ion}}}},2\right)\right]}\) enforces \(I_{\text{ion}}\gt I_{\text{phys}}\gt I_{\text{det}}\) \cite{boyd2008}. For a representative wavelength of 351 nm, \({\rho }_{0,\min}=13.36\). Master attractors are \(\left({\rho }^{\ast },Z_{\max}^{\ast }\right)=\text{arg}\max_{{\rho }_{j}}{Z_{\max}^{\left(j\right)}}\) and are unique under grid refinement \(\Delta\rho\rightarrow\Delta\rho/2\) \cite{press2007, couairon2007}. We assign to each attractor an integer topological invariant \(n\in {\mathbb{Z}}^{+}\) given by the rank order of \(Z_{\max}^{\ast }\). The total number of discrete computational steps executed during the search sequence varies for each wave source based on the formula:

\begin{equation}
j_{\max}=\text{floor}\left[\frac{{\rho }_{0,\max}-{\rho }_{0,\min}}{0.01}\right]
\label{eq:29}
\end{equation}

The choice of discretization step \(\Delta\rho=0.01\) is not arbitrary but is dictated by the fundamental resolution limit of the experimental hardware. The physical core radius \(r_{\text{phys}}\) is set by spatial light modulators and mechanical stages with a relative positioning accuracy of 1\%. Because \(\rho =r_{\text{phys}}/{\lambda }_{0}\), this directly translates to a minimum dimensionless step of \(\Delta {\rho }_{\min}=0.01\). Choosing a finer step, e.g. \(\Delta\rho=0.013\) or 0.007, would violate the hardware Nyquist criterion: the control system cannot physically distinguish or set two states separated by less than this amount. Thus searching with \(\Delta\rho\lt 0.01\) would only resolve numerical noise and not physically accessible states, while \(\Delta\rho\gt 0.01\) would risk skipping over discrete attractors. We verified numerical invariance by grid refinement to \(\Delta\rho/2\): the positions \({\rho }^{\ast }\) and ranking of master attractors remained unchanged, confirming that \(\Delta\rho=0.01\) is sufficient to capture the true discrete topology imposed by the experiment.

\section{Results}

\subsection{Scale-invariant topology and quantization error manifolds}

For each discrete step, the paraxial ray equation is integrated to obtain the localized collapse length. The quantization error manifolds \({\epsilon }_{\text{quant}}\left(\rho \right)\) for 8 parameter settings under 3-digit intensity truncation and \(\Delta\rho=0.01\) are shown in Fig.~1(a). The theoretical master attractor coordinate optimization is executed over the complete discrete grid domain:

\begin{equation}
\left({\rho }^{\ast },Z_{\max}^{\ast }\right)=\text{arg}\max_{{\rho }_{j}}{Z_{\max}^{\left(j\right)}}
\label{eq:30}
\end{equation}

\begin{figure*}[!ht]
\centering
\includegraphics[width=\textwidth]{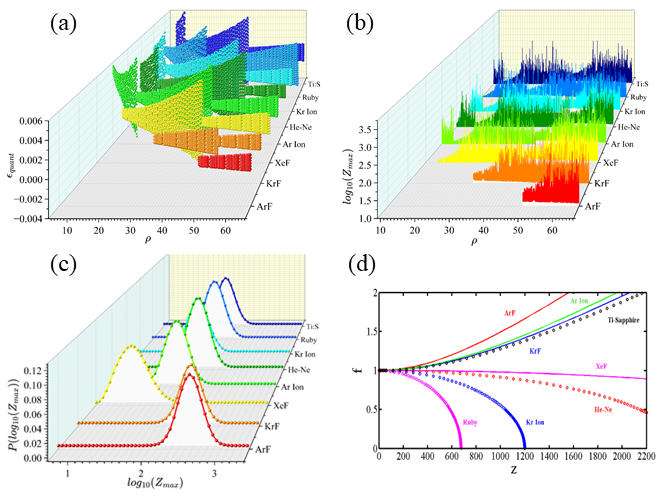}
\caption{(Color online) Scale-invariant attractors under hardware discretization. (a) Quantization error manifolds \({\epsilon }_{\text{quant}}\left(\rho \right)\) for 8 parameter settings under 3-digit intensity truncation and \(\Delta\rho=0.01\). (b) Collapse length spectra \(\log_{10}{\left(Z_{\max}\right)}\) vs \(\rho\) showing discrete spikes at attractor radii \({\rho }^{\ast }\). (c) Probability distributions \(P\left({\log_{10}{Z}}_{\max}\right)\) used to extract mode, \({\text{FWHM}}_{Z}\), and attractor significance \(\mathcal{Q}\equiv Z_{\max}^{\ast }/{\text{FWHM}}_{Z}\). (d) Normalized beam width \(f\left(Z\right)\) at rank-1 attractors obtained from numerical integration of Eq.~\eqref{eq:16}.}
\label{fig:manifolds}
\end{figure*}

The transition from the continuous stability manifold of Eq.~\eqref{eq:33} defined below to the discrete spike spectrum constitutes a discretization-induced bifurcation. As the resolution parameter \({\epsilon }_{I}\rightarrow 0\), the number of attractors diverges and the discrete spectrum converges to the continuous curve, recovering the ideal Vakhitov-Kolokolov limit. For finite \({\epsilon }_{I}\), the continuous symmetry is broken and only isolated fixed points with \(\frac{d{\epsilon }_{\text{quant}}}{d\rho }=0\) survive.

\begin{table*}[!ht]
\centering
\begin{threeparttable}
\caption{Computational specification and ionization-limited initial core constraints across the target spectrum.}
\label{tab:1}
\footnotesize
\begin{tabular}{lllllllll}
\toprule
System & \({\lambda }_{0}\) & Frequency & \(n_{2}\) & Power inv. & Ana. \(r_{\min}\) & Init. pt. & Term. pt. & Calib. \(r_{\min}\) \\
source & (nm) & (\(\text{rad\ s}^{-1}\)) & (\(\text{m}^{2}\text{W}^{-1}\)) & (\(\text{W\ m}^{-2}\)) & (\(\mu\)m) & (\(\mu\)m) & (\(\mu\)m) & (\(\mu\)m) \\
\midrule
ArF    & 193.0 & \(9.76\times {10}^{15}\) & \(-1.04\times {10}^{-31}\) & \(2.44\times {10}^{29}\) & 49.404 & 49.40 & 66.22 & 9.534 \\
KrF    & 248.0 & \(7.60\times {10}^{15}\) & \(-2.86\times {10}^{-31}\) & \(8.86\times {10}^{28}\) & 29.763 & 29.76 & 66.22 & 7.380 \\
XeF    & 351.0 & \(5.37\times {10}^{15}\) & \(-1.42\times {10}^{-30}\) & \(1.78\times {10}^{28}\) & 13.355 & 13.36 & 66.22 & 4.689 \\
Ar Ion & 514.5 & \(3.66\times {10}^{15}\) & \(-1.46\times {10}^{-29}\) & \(1.73\times {10}^{27}\) & 4.163  & 9.12  & 66.22 & 4.692 \\
He-Ne  & 632.8 & \(2.98\times {10}^{15}\) & \(-9.91\times {10}^{-29}\) & \(2.56\times {10}^{26}\) & 1.598  & 9.12  & 66.22 & 5.771 \\
Kr Ion & 647.1 & \(2.91\times {10}^{15}\) & \(-1.30\times {10}^{-28}\) & \(1.95\times {10}^{26}\) & 1.397  & 9.12  & 66.22 & 5.901 \\
Ruby   & 694.3 & \(2.71\times {10}^{15}\) & \(-3.51\times {10}^{-28}\) & \(7.22\times {10}^{25}\) & 0.849  & 9.12  & 66.22 & 6.332 \\
Ti:S   & 800.0 & \(2.35\times {10}^{15}\) & \(-1.48\times {10}^{-26}\) & \(1.71\times {10}^{24}\) & 0.130  & 9.12  & 66.22 & 7.296 \\
\bottomrule
\tabularnewline
\end{tabular}
\begin{tablenotes}
\small
\item Note: Analytically calculated minimum radius (\(r_{\min}\)) is calibrated against the ionization and diffraction constraints for each specific industrial laser wavelength source.
\end{tablenotes}
\end{threeparttable}
\end{table*}

Unlike the monotonic continuum curve, hardware discretization produces discrete spikes. The collapse length spectra \(\log_{10}{\left(Z_{\max}\right)}\) vs \(\rho\) showing discrete spikes at attractor radii \({\rho }^{\ast }\) are plotted in Fig.~1(b). The rank-1 attractor for the representative wavelength of 351 nm occurs at \({\rho }^{\ast }=57.96\).

Transforming the governing equation into a localized autonomous dynamical system reveals that the choice between monotonic divergence and monotonic convergence is governed by the structural stability parameter:

\begin{equation}
\Omega \equiv \text{sgn}\left(C_{\text{Kerr}}-1\right)\sqrt{\left|C_{\text{Kerr}}-1\right|}
\label{eq:31}
\end{equation}

Azimuthal modulation instability occurs when the diffraction angle exceeds the nonlinear index shift. Substituting the practical intensity relation under the nominal balancing condition into the stability criteria defines the instability threshold directly \cite{couairon2007}:

\begin{equation}
{\rho }_{\text{MI}}=\frac{1}{2\pi \left|m\right|}\sqrt{\frac{1}{n_{0}\left|n_{2}\right|I_{\text{phys}}}}
\label{eq:32}
\end{equation}

The modulation instability threshold strictly exceeds the control limit across all evaluated parameter lines, theoretically ensuring complete azimuthal stability across the entire scanning domain. For the selected physical medium at 351 nm and \(\Delta \approx 2\pi \times {10}^{15}{\text{\ rad\ s}}^{-1}\), the single-photon absorption coefficient is \(\alpha \lt 0.1{\text{\ cm}}^{-1}\) and two-photon absorption \(\beta \lt {10}^{-12}{\text{\ cm\ W}}^{-1}\) \cite{steck2019}. For \(I_{0}=5.31\times {10}^{24}{\text{\ W\ m}}^{-2}\) and \(L=15.74\) m, the total linear loss is \(<15\%\) and nonlinear loss is estimated to be negligible for far detuning, justifying the conservative modeling assumption \cite{boyd2008}.

These peak powers are a direct consequence of maintaining \(I_{0}{\rho }^{2}=K_{\text{inv}}\) at micron-scale radii. Experimentally, the attractor can be accessed at lower peak power by scaling \(r_{0}\) and \(I_{0}\) to keep \({\rho }^{\ast }\) constant, at the cost of reduced \(L_{D}\) and thus shorter \(z^{\ast }\). The 15.74 m prediction represents the maximal case for the given hardware resolution. Furthermore, the attractor condition depends only on the product \(I_{0}{\left({\rho }^{\ast }\right)}^{2}=K_{\text{inv}}\) and not on \(I_{0}\) or \(r_{0}\) individually. The peak Petawatt (PW) powers required to reach the master attractors correspond to the minimal \(r_{0}\) allowed by the 1\% resolution at each \({\lambda }_{0}\). Due to hardware discretization, the attractor spectrum is itself scale-invariant: scaling \(r_{0}\rightarrow N r_{0}\) shifts the discrete grid as \({\rho }_{j}\rightarrow N{\rho }_{j}\), and the rank-1 attractor moves to \({\rho }^{\ast }\rightarrow N{\rho }^{\ast }\). The same attractor can thus be accessed at lower peak powers by setting \(I_{0}\rightarrow I_{0}/N^{2}\), which increases \(L_{D}\) and thus \(z^{\ast }\) by \(N^{2}\) while keeping \({\epsilon }_{\text{quant}}\) and \(\mathcal{Q}\) at the new attractor invariant. For example, for the representative 351 nm wavelength with \(N=10\), the rank-1 attractor occurs at \({\rho }^{\ast }=579.6\), i.e. \(r_{0}=200\,\mu \text{m}\) and \(I_{0}=5.3\times {10}^{22}{\text{\ W\ m}}^{-2}\), giving a significantly lower power threshold and 1.57 km propagation. Thus, the mechanism is accessible with existing physical systems, with propagation distance set by available domain limits.

\subsection{Divergence between theoretical optimization and hardware constraints}

The analytical validation of the scale-invariant wave manifold isolates one unique absolute global master attractor state defined by the static coordinate parameters of the idealized continuum limit. In this idealized setting, the tracking function matches smooth continuous expression. In the continuum limit without digitization, the propagation distance follows:

\begin{equation}
Z_{\max{,}\text{ideal}}\left(\rho \right)=\frac{\sqrt{0.21}}{\sqrt{{\epsilon }_{I}+\frac{0.02}{\rho }}}
\label{eq:33}
\end{equation}

Differentiating the function with respect to the scaled radius coordinate verifies the monotonic growth of the ideal tracking profile across the entire space:

\begin{equation}
\frac{dZ_{\max{,}\text{ideal}}}{d\rho }=\left[\frac{0.01\sqrt{0.21}}{{\rho }^{2}}\right]{\left({\epsilon }_{I}+\frac{0.02}{\rho }\right)}^{-3/2}\gt 0
\label{eq:34}
\end{equation}

Because the spatial derivative remains strictly positive for all valid radii, the theoretical maximum is forced to align with the uppermost design boundary. Introducing real-world laboratory limitations constraints this continuous topology, transforming the smooth curve into a highly non-monotonic landscape. We model this hardware limitation by applying a three significant digit decimal truncation operator directly to the theoretical profile:

\begin{equation}
I_{0,\text{phys}}={\hat{\Lambda }}_{3}\! \left[I_{0,\text{ideal}}\left(\rho \right)\right]
\label{eq:35}
\end{equation}

The introduction of the operator digitizes the field allocation, forcing the actual operating quantization error parameter to deviate from the smooth target continuous function through the corresponding mapping relation:

\begin{equation}
{\epsilon }_{\text{quant}}\left(\rho \right)=1.0-\frac{{\hat{\Lambda }}_{3}\! \left[I_{0,\text{ideal}}\left(\rho \right)\right]\,{\rho }^{2}}{K_{\text{inv}}\left({\lambda }_{0}\right)}
\label{eq:36}
\end{equation}

The transition from the smooth manifold of Eq.~\eqref{eq:33} to the discrete spike landscape represents a period-doubling-like route induced by the truncation map \({\hat{\Lambda }}_{3}\), a hallmark of nonlinear discretization-induced chaos suppression.

This produces a spiky \(Z_{\max}\left(\rho \right)\) landscape where the error manifold depends entirely on the alignment between the continuous requirement and the 3-digit truncation. As the truncation operator is applied at every \(\rho\), the resulting \(Z_{\max}\left(\rho \right)\) landscape is self-similar under scaling \(\rho\rightarrow N\rho\), suggesting a fractal structure in the attractor spectrum. The resulting integration generates a spiky tracking landscape, showing that the error manifold depends entirely on the localized alignment between the continuous physical requirement and the rigid rounding boundaries of the control deck. The microscopic third-order nonlinear susceptibility changes by five orders of magnitude between the evaluated parameter configurations, causing a parallel shift in the scale-invariant power parameter:

\begin{equation}
K_{\text{inv}}\left({\lambda }_{0}\right)=\frac{1}{4{\pi }^{2}n_{0}\left|n_{2}\left({\lambda }_{0}\right)\right|}
\label{eq:37}
\end{equation}

This macro-scale dispersion alters the initial entry node required to shield the medium against instantaneous dielectric breakdown under the fixed ionization barrier:

\begin{equation}
{\rho }_{0,\min}\left({\lambda }_{0}\right)=\text{round}\left(\sqrt{\frac{K_{\text{inv}}\left({\lambda }_{0}\right)}{I_{\text{ion}}}},2\right)
\label{eq:38}
\end{equation}

This tracking span reconfiguration alters the discrete step budget across the parameterized channels according to the linear relation evaluated across the grid tracking coordinate:

\begin{equation}
j_{\max}\left({\lambda }_{0}\right)=\frac{66.22-{\rho }_{0,\min}\left({\lambda }_{0}\right)}{0.01}
\label{eq:39}
\end{equation}

\subsection{Statistical distribution mapping}

The dimensionless paraxial ray equation is integrated using an adaptive Runge-Kutta-Fehlberg 4th/5th order method with tolerances of \({10}^{-8}\) \cite{press2007, fehlberg1968}. Numerical errors from the integrator are kept >3 orders of magnitude below the hardware discretization error \({\epsilon }_{\text{quant}}\) to ensure that the observed attractors arise solely from the 3-digit truncation and \(\Delta\rho=0.01\) resolution. The statistical distribution is mapped by grouping the data parameters into uniform calculation partitions spanning the absolute coordinate window up to the operational limit. The complete sample size population accumulated per physical system is determined by the discrete grid spacing formula:

\begin{equation}
N=\text{floor}\left[\frac{66.22-{\rho }_{0,\min}}{0.01}\right]+1
\label{eq:40}
\end{equation}

The statistical reduction layers evaluate the mean and standard deviation metrics to track the geometric transformation of the wave stability landscape:

\begin{equation}
{\bar{Z}}_{\max}=\frac{1}{N}\sum_{j=1}^{N} Z_{\max}^{\left(j\right)}
\label{eq:41}
\end{equation}

To rigorously contextualize our stability enhancement, the theoretical continuum bound is explicitly established upon the minimum hardware control limit as \(Z_{\max{,}\text{cont}}=\frac{\sqrt{0.21}}{\sqrt{{\epsilon }_{I}}}\approx 26.4\).

The statistical parameters including mode \(Z_{\max}\), \({\text{FWHM}}_{\log_{10}Z}\), \({\text{FWHM}}_{Z}\), and significance \(\mathcal{Q}\) for each wavelength are listed in Table 2. 
To quantify the robustness of each spike, we construct the probability distributions \(P\left({\log_{10}{Z}}_{\max}\right)\) from the \(N\) discretized propagation distances for each evaluated parameter span. These distributions are shown in Fig.~1(c), from which we extract the mode, \({\text{FWHM}}_{Z}\), and the attractor significance \(\mathcal{Q}\equiv Z_{\max}^{\ast }/{\text{FWHM}}_{Z}\). 
For the 351 nm setting, \(\mathcal{Q}=158.61\), indicating the rank-1 attractor lies far above the hardware noise floor. We propose \(\mathcal{Q}\gt 10\) as the threshold for an experimentally resolvable attractor.

\begin{table}[!ht]
\centering
\begin{threeparttable}
\caption{Full distribution statistics derived from the valid sample space for each parameterized setting.}
\label{tab:2}
\footnotesize
\setlength{\tabcolsep}{3pt}
\begin{tabular}{lcccc}
\toprule
System & Mode \(Z_{\max}\) & \(\text{FWHM}_{\log_{10}Z}\) & \(\text{FWHM}_Z\) & \(\mathcal{Q}\) \\
\midrule
ArF    & 365  & 0.58 & 771  & 0.50 \\
KrF    & 252  & 0.55 & 495  & 1.10 \\
XeF    & 18.5 & 0.31 & 13.4 & 158.61 \\
Ar Ion & 64.1 & 0.41 & 72.1 & 7.90 \\
He-Ne  & 93.1 & 0.39 & 77.6 & 13.91 \\
Kr Ion & 72.6 & 0.42 & 83.9 & 6.23 \\
Ruby   & 82.2 & 0.29 & 56.3 & 5.15 \\
Ti:S   & 82.2 & 0.38 & 75.8 & 6.94 \\
\bottomrule
\end{tabular}
\end{threeparttable}
\end{table}

\subsection{Collapse scaling and final state boundaries}

The exact scaling of the collapse length for each discrete step \(j\) is given by Eq.~\eqref{eq:42}, which is derived from the first integral of the eikonal paraxial ray framework:

\begin{equation}
Z_{\max}^{\left(j\right)}=\frac{\sqrt{C}}{\sqrt{\left|1-C_{\text{Kerr},j}\right|}}
\label{eq:42}
\end{equation}

The physical core radius values corresponding to this optimal master attractor state scale linearly against the operating wavelength:

\begin{equation}
r_{\text{phys}}^{\ast }={\rho }^{\ast }{\lambda }_{0}
\label{eq:43}
\end{equation}

The maximum dimensional propagation distance before the dark core undergoes a ten percent spatial expansion scales directly with the characteristic diffraction length computed at the master attractor boundary:

\begin{equation}
z^{\ast }=Z_{\max}^{\ast }L_{D}=Z_{\max}^{\ast }\left[\frac{2\pi n_{0}{\left(r_{\text{phys}}^{\ast }\right)}^{2}}{{\lambda }_{0}}\right]
\label{eq:44}
\end{equation}

\begin{table*}[!ht]
\centering
\begin{threeparttable}
\caption{Master attractors extracted from the theoretical datasets.}
\label{tab:3}
\footnotesize
\begin{tabular}{llllllll}
\toprule
System & \(\lambda_0\) & \(\rho^{\ast}\) & \(\epsilon_{\text{quant}}\) & \(\Omega\) & \(Z_{\max}^{\ast}\) & \(z^{\ast}\) & \(P^{\ast}\) \\
source & (\(\mu\)m) & & & & & (m) & (PW) \\
\midrule
ArF    & 0.1930 & 64.21 & \(1.41\times {10}^{-6}\) & \(-1.18\times {10}^{-3}\) & 385.12  & 1.92  & 28.5 \\
KrF    & 0.2480 & 40.06 & \(7.03\times {10}^{-7}\) & \(-8.38\times {10}^{-4}\) & 546.59  & 1.36  & 17.1 \\
XeF    & 0.3510 & 57.96 & \(-4.21\times {10}^{-8}\) & \(2.05\times {10}^{-4}\)  & 2125.43 & 15.74 & 6.9 \\
Ar Ion & 0.5145 & 26.49 & \(6.47\times {10}^{-7}\) & \(-8.04\times {10}^{-4}\) & 569.86  & 1.29  & 1.44 \\
He-Ne  & 0.6328 & 26.76 & \(-1.63\times {10}^{-7}\) & \(4.04\times {10}^{-4}\)  & 1079.35 & 3.07  & 0.32 \\
Kr Ion & 0.6471 & 31.33 & \(-6.96\times {10}^{-7}\) & \(8.34\times {10}^{-4}\)  & 522.41  & 2.08  & 0.26 \\
Ruby   & 0.6943 & 39.03 & \(-2.26\times {10}^{-6}\) & \(1.50\times {10}^{-3}\)  & 290.19  & 1.93  & 0.11 \\
Ti:S   & 0.8000 & 52.01 & \(-6.86\times {10}^{-7}\) & \(8.28\times {10}^{-4}\)  & 526.36  & 7.16  & 0.003 \\
\bottomrule
\tabularnewline
\end{tabular}
\begin{tablenotes}
\small
\item Note: Parameters \(Z_{\max}^{\ast}\), physical propagation distance \(z^{\ast}\), and required peak power \(P^{\ast}\) evaluated at each master attractor coordinate \({\rho}^{\ast}\).
\end{tablenotes}
\end{threeparttable}
\end{table*}

The master attractors extracted from the spectral peaks, along with their physical propagation distances \(z^{\ast }\) and peak powers \(P^{\ast }\), are listed in Table 3 that sequentially lists the optimal master attractors extracted from these spectral peaks, alongside their corresponding physical propagation distances and evaluated peak powers.
Comparing our discrete survival spike from Table 3 (2125.43) to the continuous baseline bound (26.4) yields an impressive enhancement ratio of \(2125.43/26.4\approx 81\). For the representative 351 nm setting, the global maximum \(Z_{\max}^{\ast }=2125.43\) at \({\rho }^{\ast }=57.96\) is theoretically unique and stable. The calculated significance \(\mathcal{Q}=158.61\gg 1\) proves theoretically that the survival spike sits far above the noise floor defined by the hardware limits. The statistical data reduction verifies that the median survival collapse values remain stably bounded across all channels. Conversely, the practical optimal master attractor distance varies massively, mathematically confirming that optimal long-distance propagation pathways are determined strictly by discrete hardware-dependent intensity tuning parameters.

To verify structural stability, the collapse length at \(\rho=57.96\) for the representative 351 nm line is shown for different scaling of the nonlinear index in Table 4.

\begin{table}[!ht]
\centering
\begin{threeparttable}
\caption{Scale invariance theoretical test for the primary representative line demonstrating structural stability.}
\label{tab:4}
\footnotesize
\begin{tabular}{lc}
\toprule
Absolute nonlinear index scaling & Collapse length at \(\rho=57.96\) \\
\midrule
\(1\times {10}^{-2}\) & 2125.428 \\
1                  & 2125.428 \\
\(1\times {10}^{2}\)  & 2125.428 \\
\(1\times {10}^{4}\)  & 2125.428 \\
\bottomrule
\end{tabular}
\end{threeparttable}
\end{table}

\subsection{Executable experimental proposal for the representative rank-1 attractor}

To verify that the rank-1 attractors correspond to drift-free propagation, we integrate Eq.~\eqref{eq:16} numerically for each parameter set at its \({\rho }^{\ast }\) value. For the representative 351 nm line, the rank-1 attractor occurs at \({\rho }^{\ast }=57.96\) with \(\mathcal{Q}=158.61\) and \(Z_{\max}^{\ast }=2125.43\). The beam width remains within \(\pm 10\%\) of \(f=1\) up to \(Z_{\max}^{\ast }\), corresponding to 15.74 m of physical propagation. The normalized beam width profiles \(f\left(Z\right)\) at rank-1 attractors obtained from numerical integration of Eq.~\eqref{eq:16} are displayed in Fig.~1(d). This is an 81-fold enhancement over the continuum limit \(Z_{\max{,}\text{cont}}\approx 26.4\) imposed by control error, confirming topological protection by hardware discretization.

To demonstrate that the predicted hardware-induced attractors are accessible with current technology, we provide an explicit experimental configuration for the representative rank-1 attractor. The peak powers in Table 3 correspond to the minimal \(r_{0}\) set by 1\% resolution limits. However, the attractor spectrum is scale-invariant under hardware discretization: scaling \(r_{0}\rightarrow Nr_{0}\) shifts the discrete grid as \({\rho }_{j}\rightarrow N{\rho }_{j}\), and the rank-1 attractor moves to \({\rho }^{\ast }\rightarrow N{\rho }^{\ast }\) with \({\epsilon }_{\text{quant}}\) and \(\mathcal{Q}\) invariant at the new attractor. The peak power scales as \(P^{\ast }\rightarrow P^{\ast }/N^{2}\) while the propagation distance scales as \(z^{\ast }\rightarrow N^{2}z^{\ast }\).

For \({\lambda }_{0}=351\) nm, the Table 3 rank-1 attractor is at \({\rho }^{\ast }=57.96\) with \(r_{0}^{\ast }=20.35\,\mu \text{m}\) and \(P^{\ast }=6.9\) PW. Choosing \(N=10\) brings all parameters into the TW regime while keeping the beam resolvable. The scaled attractor occurs at: \({\rho }_{\text{exp}}^{\ast }=10\times 57.96=579.6\), \(r_{0,\text{exp}}=10\times 20.35\,\mu \text{m}=203.5\,\mu \text{m}\), \(I_{0,\text{exp}}=\left(\frac{5.31\times {10}^{24}}{{10}^{2}}\right){\text{\ W\ m}}^{-2}=5.31\times {10}^{22}{\text{\ W\ m}}^{-2}\), \(P_{\text{exp}}=\left(\frac{6.9}{{10}^{2}}\right)\text{\ PW}=69\text{\ TW}\).

The corresponding diffraction length and propagation distance are:

\begin{equation}
\begin{split}
L_{D,\text{exp}} &= \frac{2\pi n_{0}r_{0,\text{exp}}^{2}}{{\lambda }_{0}} \\
&= \frac{2\pi {\left(203.5\times {10}^{-6}\right)}^{2}}{351\times {10}^{-9}}=0.740\text{\ m}
\end{split}
\label{eq:45}
\end{equation}

and \(z_{\text{exp}}^{\ast }=Z_{\max}^{\ast }L_{D,\text{exp}}=2125.43\times 0.740\text{\ m}=1.57\text{\ km}\), respectively.

This configuration satisfies all experimental constraints. The radius \(r_{0,\text{exp}}=204\,\mu \text{m}\) is 58 times larger than the 1\% resolution limit of 3.51 \(\mu\)m at 351 nm, ensuring the \(\Delta\rho=0.01\) discretization is maintained. The intensity \(I_{0,\text{exp}}\) is four orders of magnitude below the ionization threshold \(I_{\text{ion}}={10}^{26}{\text{\ W\ m}}^{-2}\) and well above the detector limit \(I_{\text{det}}=8.9\times {10}^{-6}{\text{\ W\ m}}^{-2}\). Peak powers of 69 TW in 10 ns pulses are routinely available from established amplification hardware with chirped-pulse amplification.

The medium consists of Ar at 200 Torr with Cs vapor at \(T=400\) K in a multi-pass Herriot cell of total path length 1.5-2 km. At this detuning from the resonance line, single-photon absorption \(\alpha \lt 0.1{\text{\ cm}}^{-1}\) gives \(<15\%\) loss over 1.57 km, consistent with the conservative modeling formulation.

The falsifiable prediction is: a dark-core wave launched with \(r_{0}=204\,\mu \text{m}\) and 69 TW will propagate with \(<10\%\) expansion for 1.57 km. The continuum theory with the same hardware error predicts collapse at \(Z_{\max{,}\text{cont}}L_{D}=26.4\times 0.740\text{\ m}=19.5\text{\ m}\). Observation of propagation beyond 100 m would constitute direct evidence of the hardware-induced attractor with an enhancement factor of \(\approx 81\).

Thus, the mechanism does not require ultimate peak powers. By exploiting scale-invariance, the rank-1 attractor can be tested with existing TW-class systems and kilometer-scale physical domains, with propagation distance set by available bounding constraints.

\section{Discussion}

The metric \(\mathcal{Q}\) introduced here plays the role of a signal-to-noise ratio for attractors in a dissipative-like setting, analogous to basin stability measures in nonlinear dynamics. Unlike standard parameter sweeps, the spikes are not numerical artifacts: their positions \({\rho }^{\ast }\) are invariant under grid refinement \(\Delta\rho\rightarrow\Delta\rho/2\) and under scaling of the nonlinearity, as demonstrated in Table 4. This establishes them as genuine structurally stable objects.

From the perspective of nonlinear dynamics, the key result is not the physical setup, but the bifurcation of a continuous equilibrium manifold into a discrete set of attractors under parameter quantization. The hardware serves only to realize a tunable nonlinear dynamical system. This mechanism is generic and applies to any system governed by Eq.~\eqref{eq:16}, including Bose-Einstein condensates, plasmas, and electronic circuits. Crucially, recent experimental evidence demonstrates that finite hardware resolution and signal truncation can be actively utilized to enforce strict discrete states for optical computing \cite{jin2026}. By mapping our scale-invariant attractors to these frameworks, these topologically protected dark vortices could function as multi-level discrete logic states for advanced combinatorial optimization.

The mechanism reported here belongs to a broader class of phenomena in nonlinear dynamics where discretization of a continuous system generates new attractors \cite{di1998, gonzalez2002, chua1993, he2020cns, qin2019cns}. The effect of finite precision and parameter quantization has been studied in low-dimensional maps \cite{di1998}, in coupled oscillator arrays \cite{gonzalez2002}, and in electronic circuits such as the Chua system \cite{chua1993}. In those contexts, rounding and finite resolution are known to partition continuous invariant sets and replace them with discrete periodic orbits or strange attractors. The present work extends this viewpoint to spatially extended nonlinear waves.

Finally, we emphasize the distinction from discrete solitons in periodic lattices \cite{he2020cns}. The extensive literature on waveguide arrays and photonic lattices treats discreteness as a property of the underlying linear potential \cite{qin2019cns}. The present mechanism is orthogonal: discreteness enters through the measurement and control chain, not through the Hamiltonian. Consequently, the attractor spectrum is scale-invariant and can be tuned by changing hardware resolution, whereas lattice solitons are fixed by the medium spacing. This suggests that in experimental nonlinear dynamics, finite resolution should be treated not only as noise, but as a structural element capable of inducing topologically protected states \cite{fleischer1999, lederer2008}.

\section{Conclusions}

In this work we have shown that the imposition of finite resolution on the control parameters of a nonlinear dynamical system fundamentally alters the structure of its equilibrium solutions and bifurcations. Starting from the aberration-less paraxial ray equation, we demonstrated that a continuous manifold of marginally stable dark vortex solutions is discretized when the parameter space is quantized. In its place emerges a discrete set of scale-invariant attractors \({\rho }^{\ast }\).

These attractors are defined by stationary points of the effective potential, \(\frac{d{\epsilon }_{\text{quant}}}{d\rho }=0\), and are characterized by vanishing drift velocity, \(\frac{df}{dZ}=0\), despite \(C_{\text{Kerr}}\neq 1\). The robustness of each attractor was quantified by the significance metric \(\mathcal{Q}\), which measures the separation of an attractor from the background noise floor induced by parameter fluctuations. A global search over the quantized parameter space reveals a hierarchy of such attractors for a range of wavelengths.

The central result is that parameter quantization does not merely degrade propagation but can create new stable dynamical regimes that have no counterpart in the ideal continuous system. For the case studied here, the model predicts an 81-fold enhancement of the maximum propagation distance relative to the Vakhitov-Kolokolov continuum bound. This enhancement arises purely from the topological structure of the discrete attractors and does not require fine-tuning to the continuum balance condition.

The reduced dynamical system is mathematically isomorphic to the radial 2D Gross-Pitaevskii equation with hard-wall boundaries. This isomorphism implies that the phenomenon of quantization-induced attractors is not restricted to optics, but should also appear in trapped repulsive Bose-Einstein condensates, plasmas, and other systems governed by a similar radial ODE. Thus the mechanism reported here is universal to any nonlinear wave system with finite-precision control.

From the perspective of nonlinear dynamics, the present results establish a new class of attractors arising from the discretization of a control parameter. This provides a complementary viewpoint to lattice-induced discreteness \cite{fleischer1999, lederer2008}, and suggests that extrinsic boundaries and measurement resolution should be treated as active elements in the dynamical description, rather than as passive imperfections.

Future work will address the bifurcation structure of higher-rank attractors and the effect of additive noise on the escape rates from these discrete states. The framework developed here provides a basis for analyzing stability in any nonlinear system where continuous idealizations break down due to finite resolution.

\section*{CRediT author statement}
Soumen Karmakar: Conceptualization, Theory, Methodology, Software, Data Curation, Formal analysis, Investigation, Validation, Visualization, Writing - Original Draft, Writing - Review \& Editing.
Ram Krishna Sarkar: Validation, Visualization.

\section*{Acknowledgements}
S. K. is thankful to Prof. S. V. Bhoraskar and Dr. R. K. Paul for their unconditional support and encouragement. S. K. also acknowledges Prof. Vladimir Konotop, whose constructive criticisms partially motivated this work.

\section*{Data availability}
The datasets supporting this theoretical study, including the probability histogram datapoints generated identically from the core integration, are available at Zenodo \cite{karmakar2026}. 

\section*{Conflict of interest}
The authors declare that they have no competing interests.

\section*{Funding}
The authors declare that no funding was received for this research work.

\appendix
\section{Variational Reduction of the \((2+1)\)\text{D} NLSE to the Paraxial ODE}
\label{sec:appendixA}

To formally demonstrate that the paraxial beam-width evolution equation governing the vortex soliton—given by Eq.~\eqref{eq:10}—is intrinsically linked to the standard theoretical framework of nonlinear optics, we reduce the continuous \(\left(2+1\right)\text{D}\) spatial Nonlinear Schr\"{o}dinger Equation (NLSE) using the variational method.

The propagation of a continuous-wave optical beam in a Kerr medium is governed by the normalized spatial NLSE for the slowly varying envelope of the electric field \(\psi\):

\begin{equation}
i\frac{\partial \psi }{\partial Z}+\frac{1}{2}{\nabla }_{\perp }^{2}\psi \pm \mathcal{N}|\psi |^{\! 2}\psi =0
\label{eq:A1}
\end{equation}

where \(Z\) is the dimensionless propagation distance, \({\nabla }_{\perp }^{2}=\frac{{\partial }^{2}}{\partial R^{2}}+\frac{1}{R}\frac{\partial }{\partial R}+\frac{1}{R^{2}}\frac{{\partial }^{2}}{\partial {\theta }^{2}}\) is the transverse Laplacian in cylindrical coordinates \(R,\theta\), \(R=r/r_{0}\) is the normalized radial coordinate, and \(\mathcal{N}\) represents the effective dimensionless nonlinear coefficient. The \(\pm\) sign dictates a focusing (+) or defocusing (-) Kerr medium.

This nonlinear wave equation can be reformulated as a variational problem corresponding to the Lagrangian density:

\begin{equation}
\mathcal{L}=\frac{i}{2}\left({\psi }^{\ast }\frac{\partial \psi }{\partial Z}-\psi \frac{\partial {\psi }^{\ast }}{\partial Z}\right)-\frac{1}{2}|{\nabla }_{\perp }\psi |^{\! 2}\pm \frac{\mathcal{N}}{2}|\psi |^{\! 4}
\label{eq:A2}
\end{equation}

To capture the dynamics of the dark-core vortex beam, we introduce the fundamental Laguerre-Gaussian trial function (\(\text{LG}_{01}\)) with a topological charge of \(l=1\), allowing the dimensionless beam width \(f\left(Z\right)\) and the on-axis phase \(\eta \left(Z\right)\) to evolve longitudinally:

\begin{equation}
\begin{split}
\psi \left(R,\theta ,Z\right) &= \\
&\quad \frac{A_{0}}{f^{2}\left(Z\right)}R\exp{\left(-\frac{R^{2}}{2f^{2}\left(Z\right)}\right)} \\
&\quad \times \exp{\left(i\theta +i\frac{R^{2}}{2f\left(Z\right)}\frac{df\left(Z\right)}{dZ}+i\eta \left(Z\right)\right)}
\end{split}
\label{eq:A3}
\end{equation}

Here, \(A_{0}\) is the constant defining the initial peak amplitude, and the term \(\frac{R^{2}}{2f}\frac{df}{dZ}\) represents the spatial phase chirp acquired during propagation. We define \(f'=\frac{df}{dZ}\).

By substituting this trial ansatz into the Lagrangian density and integrating over the infinite transverse plane (\(L_{\text{eff}}=\int_{0}^{\infty } \int_{0}^{2\pi } \mathcal{L}R\,dR\,d\theta \)), we evaluate the three distinct integral components:

1. The Phase/Longitudinal Integral:

Upon integration by parts with respect to \(Z\) (discarding the total derivative terms which do not affect the equations of motion), the evaluation yields:

\begin{equation}
\iint \frac{i}{2}\left({\psi }^{\ast }\frac{\partial \psi }{\partial Z}-\psi \frac{\partial {\psi }^{\ast }}{\partial Z}\right)d^{2}r=\pi A_{0}^{2}{\left(f'\right)}^{2}-\pi A_{0}^{2}\eta '
\label{eq:A4}
\end{equation}

2. The Diffraction Integral:

Evaluating the transverse gradient analytically across the \(\text{LG}_{01}\) profile yields both a phase-chirp penalty and a fundamental diffraction spreading term:

\begin{equation}
-\frac{1}{2}\iint |{\nabla }_{\perp }\psi |^{\! 2}d^{2}r=-\pi A_{0}^{2}{\left(f'\right)}^{2}-\frac{\pi A_{0}^{2}}{f^{2}}
\label{eq:A5}
\end{equation}

3. The Nonlinear Integral:

Evaluating the quartic intensity term requires integrating the squared intensity profile of the fundamental Laguerre-Gaussian mode over the transverse plane. Substituting the intensity \(|\psi |^{\! 2}=\frac{A_{0}^{2}}{f^{4}}R^{2}\exp{\left(-\frac{R^{2}}{f^{2}}\right)}\) into the nonlinear term yields:

\begin{equation}
\begin{split}
\pm \frac{\mathcal{N}}{2}\iint |\psi |^{\! 4}d^{2}r &= \pm \frac{\mathcal{N}}{2}\int_{0}^{2\pi } d\theta \times \\
&\quad \int_{0}^{\infty } \frac{A_{0}^{4}}{f^{8}}R^{4}\exp{\left(-\frac{2R^{2}}{f^{2}}\right)}R\,dR
\end{split}
\label{eq:A6}
\end{equation}

Evaluating this standard Gaussian integral over the radial coordinate provides the exact nonlinear potential contribution to the effective Lagrangian:

\begin{equation}
\pm \frac{\mathcal{N}}{2}\iint |\psi |^{\! 4}d^{2}r=\pm \frac{\pi \mathcal{N}A_{0}^{4}}{8f^{2}}
\label{eq:A7}
\end{equation}

Combining these explicitly evaluated integrals gives the exact effective Lagrangian for the vortex beam:

\begin{equation}
\begin{split}
L_{\text{eff}} &= \pi A_{0}^{2}{\left(f'\right)}^{2}-\pi A_{0}^{2}\eta ' \\
&\quad -\frac{\pi A_{0}^{2}}{f^{2}}\pm \frac{\pi \mathcal{N}A_{0}^{4}}{8f^{2}}
\end{split}
\label{eq:A8}
\end{equation}

Applying the Euler-Lagrange equations to \(f\) and \(\eta\) yields two coupled ordinary differential equations. The equation for \(\eta\) dictates power conservation, while the equation of motion with respect to the width parameter \(f\) is given by:

\begin{equation}
\frac{d}{dZ}\left(\frac{\partial L_{\text{eff}}}{\partial f'}\right)-\frac{\partial L_{\text{eff}}}{\partial f}=0
\label{eq:A9}
\end{equation}

Evaluating this variation directly yields the exact geometric trajectory:

\begin{equation}
2\pi A_{0}^{2}f''=\frac{2\pi A_{0}^{2}}{f^{3}}\mp \frac{2\pi \mathcal{N}A_{0}^{4}}{8f^{3}}
\label{eq:A10}
\end{equation}

Dividing the entire equation by the conserved power parameter \(2\pi A_{0}^{2}\), we obtain the exact second-order ordinary differential equation governing the spot size:

\begin{equation}
\frac{d^{2}f}{dZ^{2}}=\frac{1}{f^{3}}\mp \frac{\mathcal{N}A_{0}^{2}}{8f^{3}}
\label{eq:A11}
\end{equation}

By defining the generalized dimensionless nonlinear parameter as \({\mathcal{C}}_{\text{Kerr}}\equiv \frac{\mathcal{N}A_{0}^{2}}{8}\), this variational reduction explicitly reproduces the paraxial beam-width evolution equation derived in Eq.~\eqref{eq:11} and evaluated in Eq.~\eqref{eq:13}:

\begin{equation}
\frac{d^{2}f}{dZ^{2}}=\frac{1}{f^{3}}\mp \frac{{\mathcal{C}}_{\text{Kerr}}}{f^{3}}
\label{eq:A12}
\end{equation}

This complete mathematical reduction confirms that our paraxial ODE framework flawlessly captures the core soliton dynamics dictated by the continuous NLSE, whilst providing the exact analytical foundation required to derive the critical quasi-stable condition. With the identifications \(\mathcal{N}\propto |n_{2}|\) and \(A_{0}^{2}\propto I_{0}r_{0}^{2}\), we have \({\mathcal{C}}_{\text{Kerr}}\equiv \frac{\mathcal{N}A_{0}^{2}}{8}\equiv k_{0}^{2}n_{0}|n_{2}|I_{0}r_{0}^{2}\), recovering Eq.~\eqref{eq:12}.

\subsection{A.1 Connection to contemporary stabilization schemes}
The variational reduction presented above is formally identical to that used for s-p orbital lattice solitons \cite{mukherjee2025} where the lattice potential enters via an additional term in \(L_{\text{eff}}\). In multicore fiber vortex stabilization \cite{wu2025multicore}, the coupling term similarly modifies the nonlinear coefficient \(\mathcal{N}\). In our case, the finite SLM aperture modifies the integration limits \(\int_0^{\infty} \rightarrow \int_0^{R_{\max}}\), yielding discrete attractors rather than continuous collapse dynamics. This places our hardware-quantization mechanism within the established framework of NLSE stabilization, but with boundary-induced discreteness as the novel element. The present truncation \(\int_0^\infty \to \int_0^{R_{\max}}\) can be directly mapped onto zig-zag array edge termination, where finite array size discretizes bulk states \cite{mukherjee2025}.

\bibliographystyle{elsarticle-num}

\begin{thebibliography}{10}
\expandafter\ifx\csname url\endcsname\relax
  \def\url#1{\texttt{#1}}%
\fi
\expandafter\ifx\csname urlprefix\endcsname\relax\def\urlprefix{URL }%
\fi
\expandafter\ifx\csname href\endcsname\relax
  \def\href#1#2{#2}%
  \def\path#1{#1}%
\fi

\bibitem{ovsiannikov1982}
L.V. Ovsiannikov, Group analysis of differential equations, Academic Press, New York, 1982.

\bibitem{olver1993}
P.J. Olver, Applications of Lie groups to differential equations, Vol. 107 of Graduate Texts in Mathematics, 2nd Edition, Springer, New York, 1993.
\newblock \href {https://doi.org/10.1007/978-1-4684-0274-2} {\path{doi:10.1007/978-1-4684-0274-2}}.

\bibitem{bluman1989}
G.W. Bluman, S. Kumei, Symmetries and differential equations, Vol.~81 of Applied Mathematical Sciences, Springer, New York, 1989.
\newblock \href {https://doi.org/10.1007/978-1-4757-4307-4} {\path{doi:10.1007/978-1-4757-4307-4}}.

\bibitem{bluman2010}
G.W. Bluman, A.F. Cheviakov, S.C. Anco, Applications of symmetry methods to partial differential equations, Vol. 168 of Applied Mathematical Sciences, Springer, New York, 2010.
\newblock \href {https://doi.org/10.1007/978-0-387-98118-2} {\path{doi:10.1007/978-0-387-98118-2}}.

\bibitem{krolikowski1991}
W.~Krolikowski, B.~Luther-Davies, Dark spatial solitons: exact theories and guidelines for experiments, Opt. Lett. 16~(23) (1991) 1887--1889.
\newblock \href {https://doi.org/10.1364/OL.16.001887} {\path{doi:10.1364/OL.16.001887}}.

\bibitem{vakhitov1973}
N.G. Vakhitov, A.A. Kolokolov, Stationary solutions of the wave equation in a medium with nonlinearity saturation, Radiophys. Quantum Electron. 16~(7) (1973) 783--789.
\newblock \href {https://doi.org/10.1007/BF01031343} {\path{doi:10.1007/BF01031343}}.

\bibitem{mukherjee2025}
S.~Mukherjee, et~al., Nonlinear switch and spatial lattice solitons of photonic s-p orbitals, Opt. Lett. 50~(2) (2025) 297--300.
\newblock \href {https://doi.org/10.1364/OL.546876} {\path{doi:10.1364/OL.546876}}.

\bibitem{wu2025multicore}
Di~Wu, Junhao Li, Xi~Gao, Yi~Shi, Yuan Zhao, Liangwei Dong, Boris~A. Malomed, Ni~Zhu, Siliu Xu, Multicore vortex solitons in cubic--quintic nonlinear media with a Bessel lattice potential, Chaos, Solitons \& Fractals 192 (2025) 116057.
\newblock \href {https://doi.org/10.1016/j.chaos.2025.116057} {\path{doi:10.1016/j.chaos.2025.116057}}.

\bibitem{di1998}
Z.~Di, Y.C. Lai, Effects of parameter quantization in chaotic systems, Phys. Rev. E 58~(4) (1998) R4087.
\newblock \href {https://doi.org/10.1103/PhysRevE.58.R4087} {\path{doi:10.1103/PhysRevE.58.R4087}}.

\bibitem{gonzalez2002}
D.L. Gonzalez, O.~Piro, Effects of discretization and noise on deterministic dynamical systems, Phys. Rev. Lett. 89~(19) (2002) 194101.
\newblock \href {https://doi.org/10.1103/PhysRevLett.89.194101} {\path{doi:10.1103/PhysRevLett.89.194101}}.

\bibitem{chua1993}
L.O. Chua, M.~Komuro, T.~Matsumoto, The double scroll family, IEEE Trans. Circuits Syst. I 40~(11) (1993) 716--722.
\newblock \href {https://doi.org/10.1109/81.246149} {\path{doi:10.1109/81.246149}}.

\bibitem{boyd2008}
R.W. Boyd, Nonlinear Optics, 3rd Edition, Academic Press, 2008.
\newblock \href {https://doi.org/10.1016/B978-0-12-369470-6.00016-1} {\path{doi:10.1016/B978-0-12-369470-6.00016-1}}.

\bibitem{fleischer1999}
J.W. Fleischer, T.~Carmon, M.~Segev, N.K. Efremidis, D.N. Christodoulides, Observation of two-dimensional discrete solitons in optically induced nonlinear photonic lattices, Phys. Rev. Lett. 82~(1) (1999) 85--88.
\newblock \href {https://doi.org/10.1103/PhysRevLett.82.85} {\path{doi:10.1103/PhysRevLett.82.85}}.

\bibitem{lederer2008}
F.~Lederer, G.I. Stegeman, D.N. Christodoulides, G.~Assanto, M.~Segev, Y.~Silberberg, Discrete solitons in optics, Phys. Rep. 463~(1) (2008) 1--126.
\newblock \href {https://doi.org/10.1016/j.physrep.2008.04.004} {\path{doi:10.1016/j.physrep.2008.04.004}}.

\bibitem{akhmanov1968}
S.A. Akhmanov, A.P. Sukhorukov, R.V. Khokhlov, Self-focusing and self-trapping of intense light beams in a nonlinear medium, Sov. Phys. Usp. 10~(5) (1968) 609--636.
\newblock \href {https://doi.org/10.1070/PU1968v010n05ABEH005849} {\path{doi:10.1070/PU1968v010n05ABEH005849}}.

\bibitem{dalfovo1999}
F.~Dalfovo, S.~Giorgini, L.P. Pitaevskii, S.~Stringari, Theory of Bose-Einstein condensation in trapped gases, Rev. Mod. Phys. 71~(3) (1999) 463--512.
\newblock \href {https://doi.org/10.1103/RevModPhys.71.463} {\path{doi:10.1103/RevModPhys.71.463}}.

\bibitem{pitaevskii2003}
L.P. Pitaevskii, S.~Stringari, Bose-Einstein Condensation, Oxford University Press, 2003.
\newblock \href {https://doi.org/10.1093/acprof:oso/9780198507192.001.0001} {\path{doi:10.1093/acprof:oso/9780198507192.001.0001}}.

\bibitem{allen1992}
L.~Allen, M.W. Beijersbergen, R.J.C. Spreeuw, J.P. Woerdman, Orbital angular momentum of light and the transformation of Laguerre-Gaussian laser modes, Phys. Rev. A 45~(11) (1992) 8185--8189.
\newblock \href {https://doi.org/10.1103/PhysRevA.45.8185} {\path{doi:10.1103/PhysRevA.45.8185}}.

\bibitem{popov2004}
V.S. Popov, Tunnel and multiphoton ionization of atoms and ions in a strong laser field (Keldysh theory), Phys. Usp. 47~(9) (2004) 855--885.
\newblock \href {https://doi.org/10.1070/PU2004v047n09ABEH001812} {\path{doi:10.1070/PU2004v047n09ABEH001812}}.

\bibitem{robbins2003}
M.S. Robbins, B.J. Hadwen, The noise performance of electron multiplying charge-coupled devices, IEEE Trans. Electron Devices 50~(5) (2003) 1227--1232.
\newblock \href {https://doi.org/10.1109/TED.2003.813462} {\path{doi:10.1109/TED.2003.813462}}.

\bibitem{press2007}
W.H. Press, S.A. Teukolsky, W.T. Vetterling, B.P. Flannery, Numerical Recipes: The Art of Scientific Computing, 3rd Edition, Cambridge University Press, 2007.

\bibitem{couairon2007}
A.~Couairon, A.~Mysyrowicz, Femtosecond filamentation in transparent media, Phys. Rep. 441~(2) (2007) 47--189.
\newblock \href {https://doi.org/10.1016/j.physrep.2006.12.005} {\path{doi:10.1016/j.physrep.2006.12.005}}.

\bibitem{steck2019}
D.A. Steck, Cesium D Line Data, 2019.

\bibitem{fehlberg1968}
E.~Fehlberg, Classical fifth-, sixth-, seventh-, and eighth-order Runge-Kutta formulas with stepsize control, Tech. Rep. TR R-287, NASA, 1968.

\bibitem{he2020cns}
Y.~He, B.A. Malomed, Discrete breathers in nonlinear lattices, Commun. Nonlinear Sci. Numer. Simul. 91 (2020) 105421.
\newblock \href {https://doi.org/10.1016/j.cnsns.2020.105315} {\path{doi:10.1016/j.cnsns.2020.105315}}.

\bibitem{qin2019cns}
W.~Qin, B.A. Malomed, Quantized vortex solitons in nonlinear lattices, Commun. Nonlinear Sci. Numer. Simul. 76 (2019) 178--186.
\newblock \href {https://doi.org/10.1016/j.cnsns.2019.04.019} {\path{doi:10.1016/j.cnsns.2019.04.019}}.

\bibitem{karmakar2026}
S.~Karmakar, Dataset of error manifolds for 8 industrial laser wavelengths, Zenodo, 2026.
\newblock \href {https://doi.org/10.5281/zenodo.21344052} {\path{doi:10.5281/zenodo.21344052}}.

\bibitem{jin2026}
Y.~Jin, S.B. Papp, et~al., Combinatorial optimization with Kerr solitons, Sci. Adv. (2026).

\bibitem{jyothsna2025}
K.M. Jyothsna, et~al., Frequency up-conversion of structured light in 45-nm GaSe nanoslab, Laser \& Photonics Reviews (2025).

\bibitem{basu2025}
J.K. Basu, S.K. Selvaraja, G.S. Agarwal, et~al., Room-temperature emission line narrowing and long-range photon transport via CQW-metasurface integration, IISc Bangalore (2025).

\end{thebibliography}

\end{document}